%% file: main.tex
\documentclass[preprint,times]{elsarticle}

\usepackage{amssymb}
\usepackage{hyperref}
\usepackage{booktabs}
\usepackage{tabularx}
\usepackage{listings}
\usepackage{colortbl}
\usepackage{placeins}
\makeatletter\@beginparpenalty=10000\makeatother
\usepackage{xcolor}
\definecolor{linkblue}{RGB}{0,102,153}
\hypersetup{colorlinks}
\AtBeginDocument{\hypersetup{allcolors=linkblue}\urlstyle{same}\DeclareUrlCommand\path{\urlstyle{same}}}
\makeatletter
\def\emailauthor#1#2{\stepcounter{ead}\g@addto@macro\@elseads{\raggedright\let\corref\@gobble\eadsep\href{mailto:#1}{\ttfamily #1} (#2)\def\eadsep{\unskip,\space}}}
\makeatother
\begin{document}
\renewcommand{\labelenumii}{\arabic{enumi}.\arabic{enumii}}

\begin{frontmatter}

\title{\texorpdfstring{\raisebox{-0.12em}{\includegraphics[height=0.95em]{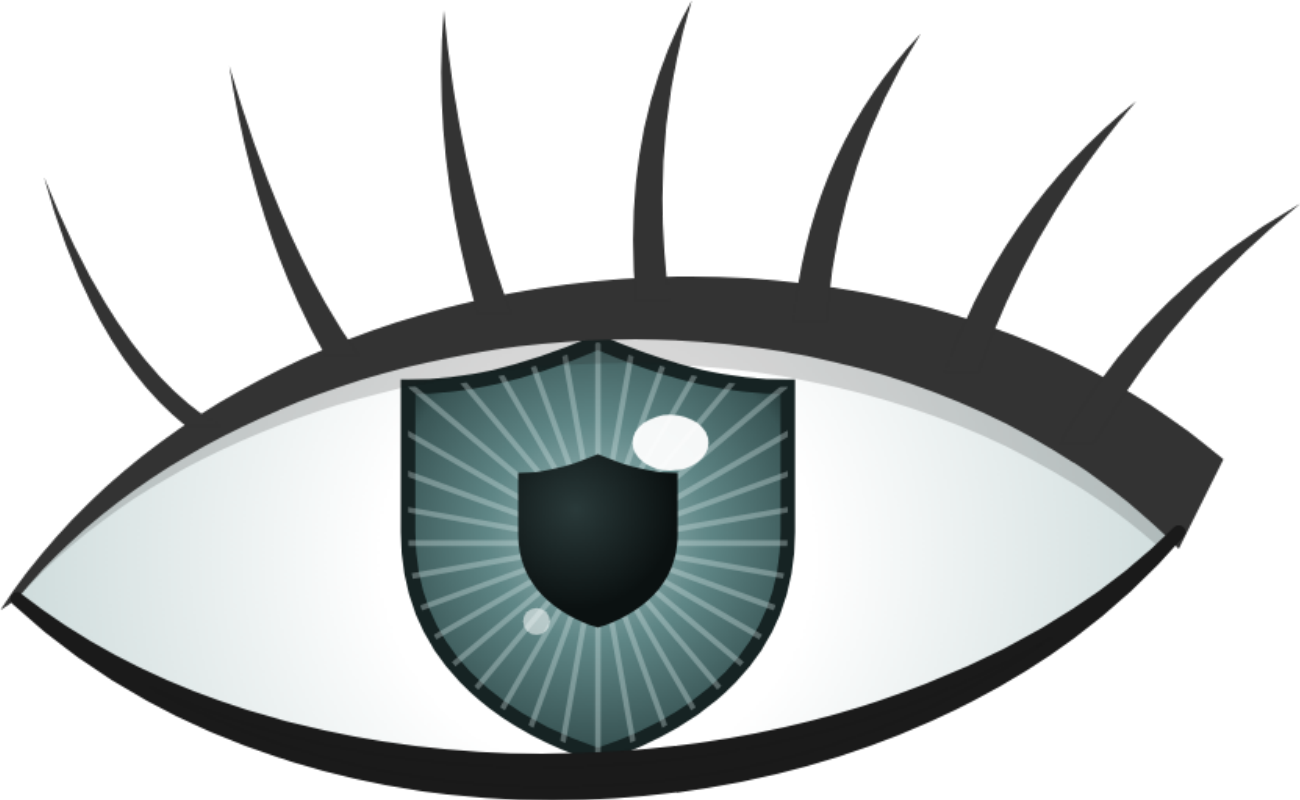}}\ }{}LensGuard: A Python tool for testing automated image evaluators against human judgements}

\author{Nazmus Ashrafi}
\ead{nazmus.s.ashrafi@gmail.com}

\address{Independent Researcher, Bangladesh}

\input{sections/00-abstract}

\end{frontmatter}

\input{sections/00-metadata}

\input{sections/01-motivation}

\input{sections/02-software}

\input{sections/03-examples}

\input{sections/04-impact}

\input{sections/05-conclusions}

\appendix
\input{sections/06-appendix}

\section*{CRediT authorship contribution statement}
\textbf{Nazmus Ashrafi:} Conceptualization, Methodology, Software, Validation, Formal analysis, Investigation, Data curation, Visualization, Writing -- original draft, Writing -- review \& editing.

\section*{Declaration of competing interest}
The author declares that they have no known competing financial interests or personal relationships that could have appeared to influence the work reported in this paper.

\section*{Funding}
This research did not receive any specific grant from funding agencies in the public, commercial, or not-for-profit sectors. 

\section*{Data availability}
The human verdicts, evaluator scores, data splits and results of the editing and image-quality studies are available on Zenodo~\cite{ashrafi2026data}. The data of the personalized-generation study are included in LensGuard.

\section*{Declaration of generative AI and AI-assisted technologies in the manuscript preparation process}
While preparing the software and the manuscript, the author used Claude Code and Codex to assist with programming and to draft and edit the text. The scientific results were computed from human verdicts and evaluator scores, not generated by these tools. The author has reviewed and edited the content and takes full responsibility for it.

\bibliographystyle{elsarticle-num}
\bibliography{references}

\end{document}

%% file: sections/00-abstract.tex
\begin{abstract}
Automated evaluators, from image metrics to LLM judges, score generated and processed images in place of human reviewers, yet their agreement with human judgement varies across tasks. In some studies, researchers use human verdicts to set score thresholds manually, and repeat this work for each study. We developed LensGuard, an open-source, local-first Python tool for testing automated evaluators on images from the task of interest. LensGuard collects blind human accept/reject verdicts or imports existing ones, then fits a threshold for each evaluator on calibration images. It tests each threshold once on held-out images and reports Youden's $J$, a measure of agreement beyond chance, with a 95\% confidence interval. The software enforces the order of these steps within each project. Three case studies with held-out sets of 24 to 54 images illustrate this workflow. For the image metric LPIPS, agreement exceeded chance for image quality but could not be distinguished from chance for instruction-guided editing. Researchers can thus choose evaluators based on measured agreement with human verdicts.

\end{abstract}

\begin{keyword}
Image quality metrics \sep Human evaluation \sep Image generation \sep LLM judges \sep Threshold selection \sep Held-out evaluation

\end{keyword}

%% file: sections/00-metadata.tex
\begin{table}[!t]
{\normalsize\textbf{Code metadata}\par\medskip}
\begin{tabular}{|l|p{0.36\textwidth}|>{\raggedright\arraybackslash}p{0.49\textwidth}|}
\hline
\textbf{Nr.} & \textbf{Code metadata description} & \textbf{Value} \\
\hline
C1 & Current code version & v0.1.1 \\
\hline
C2 & Permanent GitHub link to code/repository used for this code version & \url{https://github.com/nazmus-ashrafi/LensGuard/tree/v0.1.1}; archived at Zenodo, \href{https://doi.org/10.5281/zenodo.25812229}{doi:10.5281/zenodo.25812229} \\
\hline
C3 & Legal Code License   & MIT License \\
\hline
C4 & Code versioning system used & git \\
\hline
C5 & Software code languages, tools, and services used & Python and TypeScript; FastAPI, SQLite and React; optional: PyTorch and transformers (image metrics), Matplotlib (figure export), Ollama (LLM judges) \\
\hline
C6 & Compilation requirements, operating environments \& dependencies & No compilation (pure Python wheel on \href{https://pypi.org/project/lensguard/0.1.1/}{PyPI}); Linux, macOS or Windows; Python 3.12 or later; dependencies in \texttt{pyproject.toml}, exact versions in \texttt{uv.lock} (including PyTorch 2.13.0); a GPU is optional \\
\hline
C7 & If available Link to developer documentation/manual & \url{https://github.com/nazmus-ashrafi/LensGuard/blob/v0.1.1/README.md} \\
\hline
C8 & Support email for questions & \href{mailto:nazmus.s.ashrafi@gmail.com}{nazmus.s.ashrafi@gmail.com} \\
\hline
\end{tabular}
\caption{Code metadata}
\label{tab:metadata}
\end{table}

%% file: sections/01-motivation.tex
\section{Motivation and significance\label{sec:motivation}}

Researchers use automated image evaluators to benchmark image generation and editing methods~\cite{peng2025dreambench,ku2024imagenhub} and to accept or reject generated images by applying a threshold to an evaluator's score~\cite{kharlapenko2026rise,bhatnagar2026samples}. The choice of evaluator can influence which methods are reported to perform better and which images are retained, with implications for the design and analysis of image generation and processing methods. In commercial image-processing pipelines, automated evaluators can also screen outputs when human review at scale would be too costly.

\begin{figure}[!t]
\centering
\includegraphics[width=\linewidth]{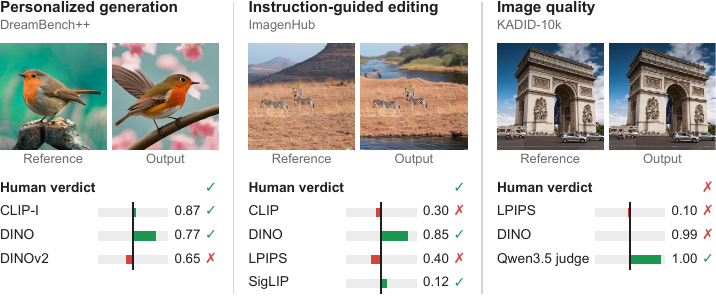}
\caption{Human and evaluator decisions (tick: accept, cross: reject) on one illustrative calibration pair from each case study. Vertical line: the evaluator's fitted threshold; scores to its right are accepted.}
\label{fig:evaluators}
\end{figure}

Automated evaluators range from image metrics such as CLIP, DINO and LPIPS to large language model (LLM) judges. Their scores can diverge from human judgements~\cite{ku2024imagenhub,han2026evalmuse}, and different evaluators can reach different decisions on the same image, as shown in Fig.~\ref{fig:evaluators}.

In the instruction-guided editing example, CLIP and SigLIP both compare the edited image with its target description, but only SigLIP accepts it, as did the reviewer. DINO and LPIPS both compare it with its source, but only DINO accepts it. In the image-quality example, the LLM judge accepts a degraded photograph against the human verdict.

Researchers and practitioners therefore face two decisions: which evaluator to use for a given task, and where to set its threshold. Individual studies have used human labels to select a threshold for an automated judge~\cite{kharlapenko2026rise} or to measure agreement between automated judges and human reviewers~\cite{ji2026servimage}.

We developed LensGuard to support these decisions in fields ranging from generative modelling to image quality assessment. It measures how closely each evaluator's decisions agree with human verdicts on images that were not used to fit its threshold. LensGuard runs locally, requires no account or paid service and keeps images on the researcher's machine by default.

\subsection{Testing evaluators\label{sec:testing}}

\begin{figure}[!t]
\centering
\includegraphics[width=\linewidth]{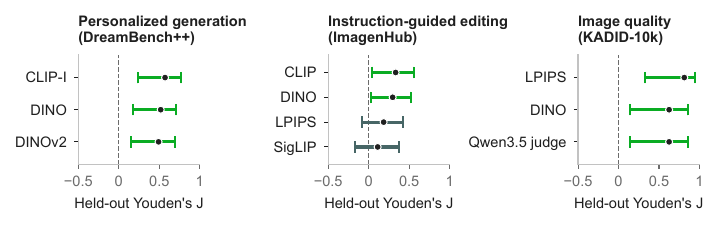}
\caption{Held-out Youden's $J$ with its 95\% interval for each evaluator in the three case studies (44, 54 and 24 held-out pairs). Green intervals lie above zero, the chance level.}
\label{fig:heldout}
\end{figure}

Validating an evaluator means measuring how closely its decisions agree with human verdicts on images not used to set its threshold. Kowalik-Urbaniak et al.~\cite{kowalik2014lossless}, for example, derived thresholds for image metrics from radiologists' decisions on compressed medical images and verified them on a separate test set. LensGuard reports this agreement as Youden's $J$ with a 95\% interval. In Fig.~\ref{fig:heldout}, LPIPS, DINO and the LLM judge exceed chance for image quality. For instruction-guided editing, CLIP and DINO exceed chance, whereas LPIPS and SigLIP cannot be distinguished from chance, as their intervals include zero. An evaluator that exceeds chance on one task can therefore give an inconclusive result on another, as LPIPS does here. Section~\ref{sec:examples} and \ref{app:cases} describe the studies.

\begin{figure}[!t]
\centering
\includegraphics[width=\linewidth]{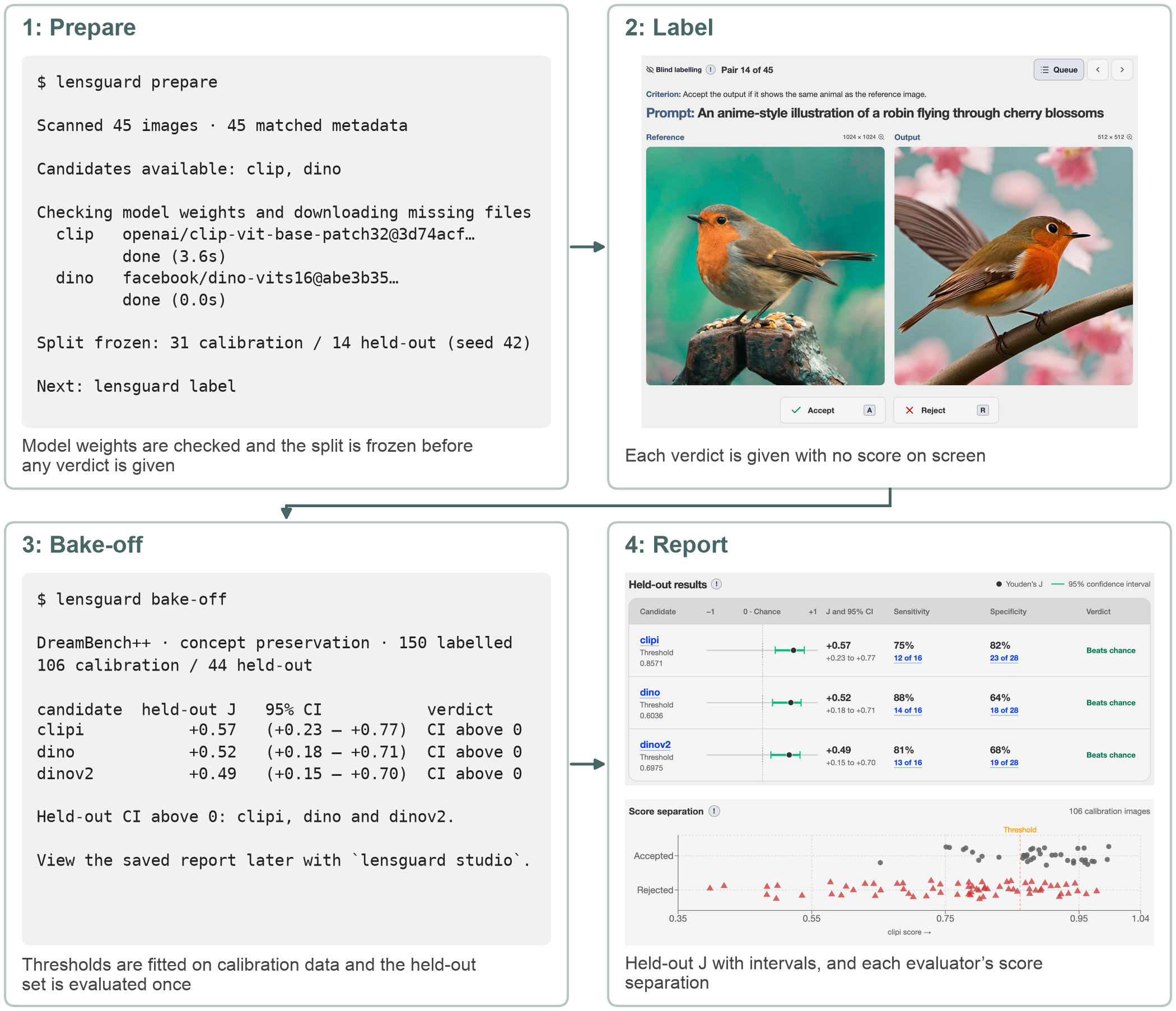}
\caption{The four steps of a LensGuard project (excerpts), shown on the packaged demo, the personalized-generation case study. Steps~1 and~2 use 45 of its 150 image pairs.}
\label{fig:workflow}
\end{figure}

Human verdicts are best given without knowledge of the evaluators' scores. STARD 2015, a reporting guideline for diagnostic accuracy studies, asks whether the results of the test under evaluation were available to the assessors of the reference standard~\cite{bossuyt2015stard}, and the radiologists in~\cite{kowalik2014lossless} were not told the compression ratios. In LensGuard's Label screen, verdicts are given before any evaluator scores the images (step~2 of Fig.~\ref{fig:workflow}). Imported verdicts are recorded as such, because LensGuard cannot verify how they were collected.

Validation also matters when training data are filtered by an evaluator's score, as with the CLIP similarity threshold of 0.28 used for the English image--text pairs of LAION-5B~\cite{schuhmann2022laion}. For such filters, fitting the threshold on labelled data and measuring its agreement with human verdicts on separate labelled data helps to prevent overfitting~\cite{collot2026balanced}.

Other resources cover parts of the validation process. Metric libraries compute scores,\footnote{\raggedright IQA-PyTorch, \url{https://github.com/chaofengc/IQA-PyTorch}; PIQ, \url{https://github.com/photosynthesis-team/piq}; TorchMetrics, \url{https://github.com/Lightning-AI/torchmetrics}; EvalGIM, \url{https://github.com/facebookresearch/EvalGIM}.\par} benchmarks~\cite{han2026evalmuse} and perception-experiment software~\cite{clifford2025iqmvis} provide human judgements, and tools such as EvalGen~\cite{shankar2024validates} test LLM judges of text against human grades (Table~\ref{tab:resources}). LensGuard covers the whole process for images, from blind labelling or imported verdicts to a single held-out test of each threshold, and enforces the order of the steps.

\begin{table}[!t]
\centering
\fontsize{9}{11}\selectfont
\caption{Comparison of LensGuard with other resources for evaluating automated image evaluators, grouped by their role in validating an evaluator.}
\label{tab:resources}
\renewcommand{\arraystretch}{1.1}
\setlength{\tabcolsep}{5pt}
\begin{tabularx}{\textwidth}{@{}>{\raggedright\arraybackslash}p{107pt}>{\raggedright\arraybackslash}p{65pt}>{\raggedright\arraybackslash}p{67pt}>{\raggedright\arraybackslash}X@{}}
\toprule
\textbf{Role and examples} & \textbf{Human judgements used} & \textbf{How agreement is assessed} & \textbf{Main limitation for one's own images} \\
\midrule
\textbf{Compute scores.} Metric libraries: IQA-PyTorch, PIQ, TorchMetrics, EvalGIM & None, or public IQA datasets for benchmarking & Correlation on public datasets, where reported & Scores are computed, not tested against the user's verdicts \\
\arrayrulecolor{black!35}\specialrule{0.3pt}{1.5pt}{1.5pt}\arrayrulecolor{black}
\textbf{Provide human judgements.} Benchmarks: EvalMuse-40K~\cite{han2026evalmuse}, ImagenHub~\cite{ku2024imagenhub}, DreamBench++~\cite{peng2025dreambench} & The benchmark's annotations & Correlation with human ratings & Results hold for the benchmark's images and task \\
\arrayrulecolor{black!35}\specialrule{0.3pt}{1.5pt}{1.5pt}\arrayrulecolor{black}
\textbf{Collect human judgements.} Perception-experiment software: IQM-Vis~\cite{clifford2025iqmvis}, PsychoPy & Perception experiments, e.g.\ 2AFC and JND (IQM-Vis) & Correlation with perception scores (IQM-Vis) & Perceived quality, not accept/reject decisions \\
\arrayrulecolor{black!35}\specialrule{0.3pt}{1.5pt}{1.5pt}\arrayrulecolor{black}
\textbf{Test LLM judges.} Judge-validation tools: EvalGen~\cite{shankar2024validates}, MetaEvaluator, Future AGI & Grades of LLM outputs by users or annotators & Agreement with the grades; Future AGI also selects a pass threshold & Designed for LLM and agent outputs \\
\arrayrulecolor{black!35}\specialrule{0.3pt}{1.5pt}{1.5pt}\arrayrulecolor{black}
\textbf{Test evaluators within one study.} Study-specific thresholds: RISE~\cite{kharlapenko2026rise}, Kowalik-Urbaniak et al.~\cite{kowalik2014lossless} & Labels collected for that study & Varies by study (e.g.\ a disjoint test set in~\cite{kowalik2014lossless}) & Repeated by hand for each study \\
\midrule
\textbf{Collect verdicts, compute scores and test evaluators.} LensGuard & Binary verdicts given before scoring, or imported and recorded as such & Youden's $J$ with 95\% intervals; threshold fitted on calibration data and tested once on held-out data & Accept/reject decisions on images only \\
\bottomrule
\end{tabularx}
\par\smallskip
{\fontsize{8}{9.5}\selectfont\raggedright Software cited by URL: PsychoPy, \url{https://www.psychopy.org}; MetaEvaluator, \url{https://github.com/govtech-responsibleai/meta-evaluator}; Future AGI Agent Learning Kit, \url{https://github.com/future-agi/agent-learning-kit}.\par}
\end{table}

Fig.~\ref{fig:workflow} shows these steps in LensGuard. In its browser-based Studio, researchers give verdicts (step~2) and inspect how far the scores of accepted and rejected images overlap (step~4).

%% file: sections/02-software.tex
\section{Software description}

\begin{figure}[!t]
  \centering
  \includegraphics[width=\linewidth]{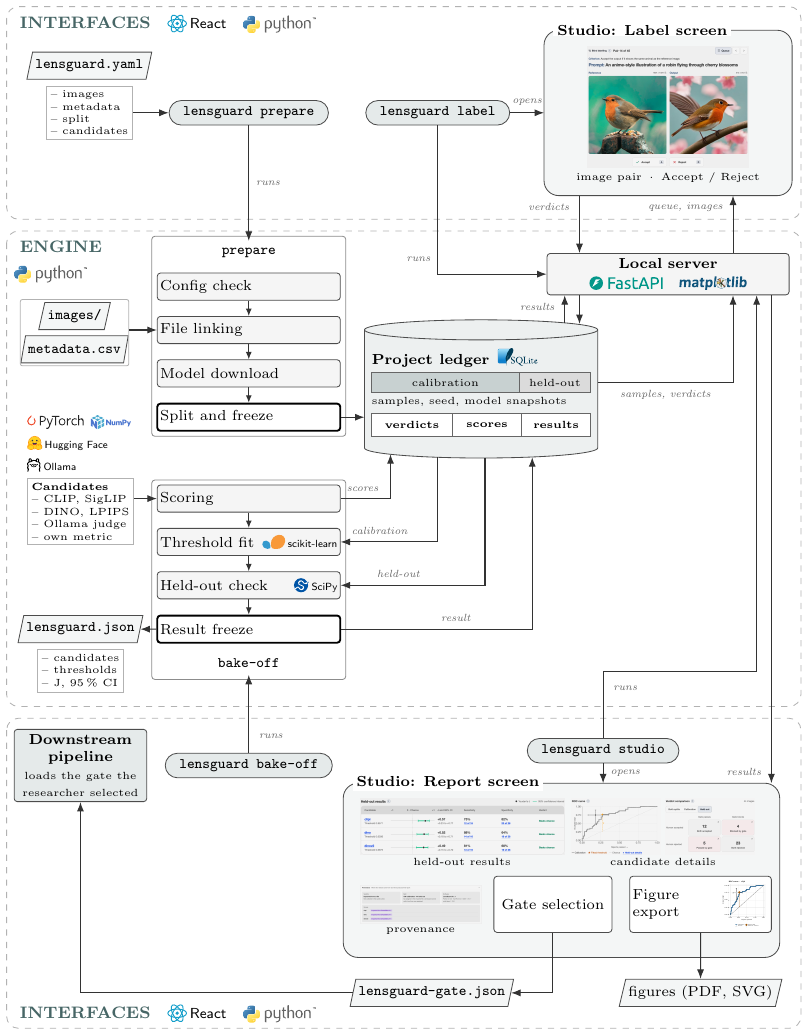}
  \caption{Software architecture of LensGuard: the interfaces (top and bottom bands) and the engine they share (middle).}
  \label{fig:architecture}
\end{figure}

LensGuard brings the labelling, threshold fitting and held-out testing of automated evaluators into one workflow, which runs locally through a command-line interface and a browser-based Studio (Fig.~\ref{fig:architecture}). It includes four standard image metrics, CLIP~\cite{radford2021clip}, SigLIP~\cite{zhai2023siglip}, DINO~\cite{caron2021dino} and LPIPS~\cite{zhang2018lpips}, and supports local LLM judges configured in YAML; the scores of any other metric are read from a file. Human verdicts are given blind in the Studio or imported. For each evaluator, LensGuard reports the held-out agreement with these verdicts, a score separation plot and a receiver operating characteristic (ROC) curve. Images on which an evaluator and the human verdict differ can be opened from the Report and inspected beside their references.

\subsection{Software architecture}

Fig.~\ref{fig:architecture} shows the interfaces of LensGuard and the engine they share. The engine is written in Python. The command-line interface uses Typer, and a local FastAPI server delivers the Studio, a React application, to the browser. The samples, split, verdicts, scores and results of a project are kept in one SQLite file, the ledger. The image metrics use PyTorch~\cite{paszke2019pytorch}, transformers~\cite{wolf2020transformers} and NumPy~\cite{harris2020numpy}, and LLM judges run through Ollama. Thresholds are fitted with scikit-learn~\cite{pedregosa2011scikit}, intervals computed with SciPy~\cite{virtanen2020scipy}, and figures exported with Matplotlib~\cite{hunter2007matplotlib}.

The Python package is tested with pytest and the Studio with Vitest. \href{https://github.com/nazmus-ashrafi/LensGuard/blob/v0.1.1/.github/workflows/ci.yml}{Continuous integration} runs the offline tests on Linux, macOS and Windows and checks the wheel. The \href{https://github.com/nazmus-ashrafi/LensGuard/blob/v0.1.1/README.md}{README} documents each step and the methodology, and the Studio explains its charts.

\subsection{Software functionalities}

\subsubsection{Quantitative analysis}

The main result for each evaluator is Youden's $J$ on the held-out images, $J$ = sensitivity + specificity $-$~1, with its 95\% interval (Newcombe's method~11~\cite{newcombe1998interval}). Sensitivity is the share of accepted images that the evaluator passes, and specificity the share of rejected images that it blocks. Unlike accuracy, $J$ is 0 for an evaluator that blocks every image, even when most verdicts are rejections. Before the held-out evaluation, LensGuard states how many held-out images were accepted and rejected, because even a high $J$ can be inconclusive when either number is small.

\begin{figure}[!t]
\centering
\includegraphics[width=0.8\linewidth]{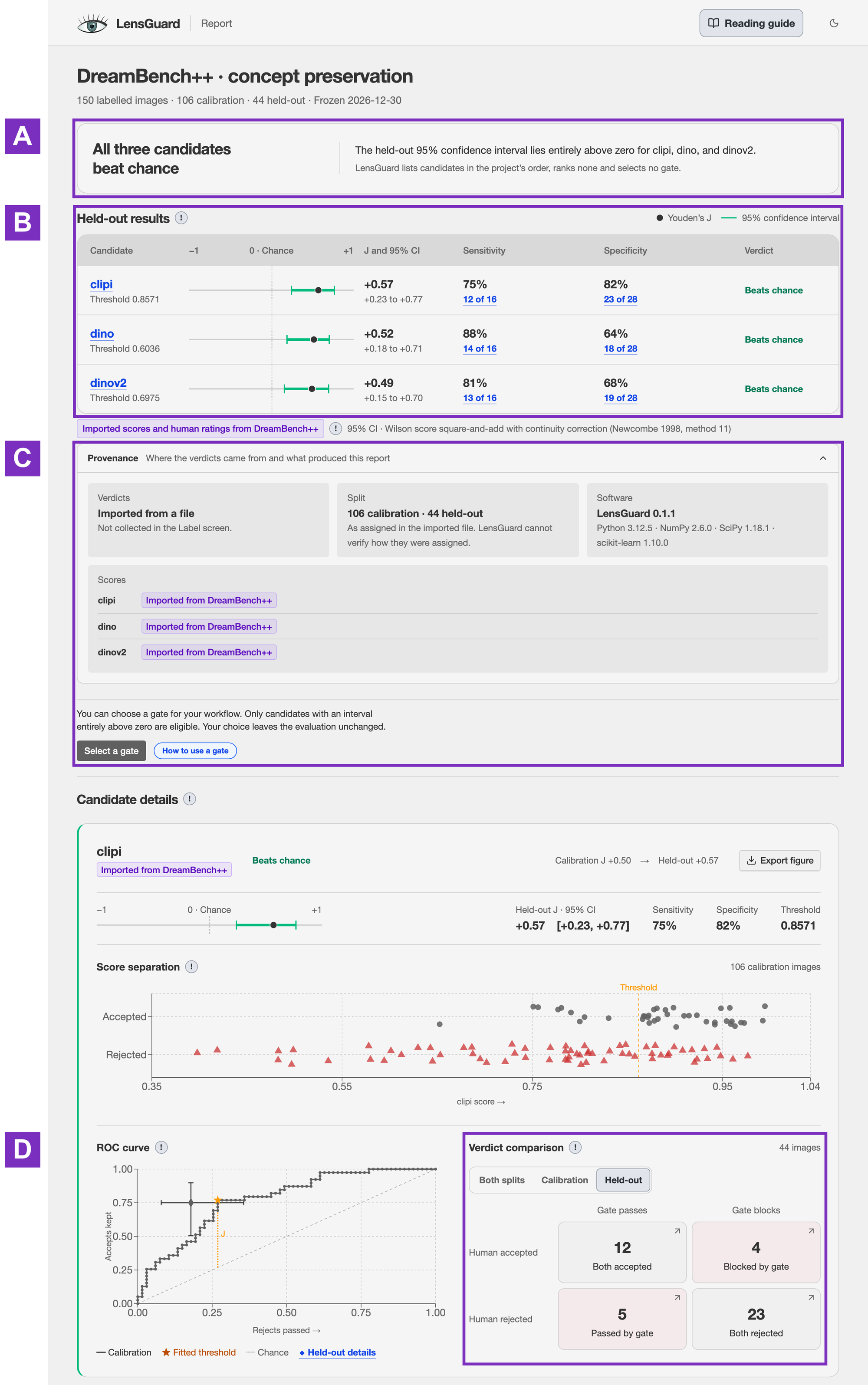}
\caption{The LensGuard Report. A: summary of the held-out results. B: held-out results for each evaluator. C: provenance and gate selection. D: verdict comparison for one evaluator.}
\label{fig:report}
\end{figure}

Two charts accompany each result. The separation plot shows how far the scores of accepted and rejected calibration images overlap around the fitted threshold, and the ROC curve compares the calibration fit with the held-out result (\emph{Score separation} and \emph{ROC curve} in Fig.~\ref{fig:report}). The Report lists the evaluators in the configured order, with $J$, its interval, sensitivity and specificity (Fig.~\ref{fig:report}B), and names those whose interval lies above zero (Fig.~\ref{fig:report}A).

Each result is frozen in \texttt{lensguard.json} with its thresholds, model snapshots, sample sizes, intervals and date. Figures export as PDF or SVG. A tested evaluator can also be used to accept or reject new images. For this, the researcher selects one whose interval lies above zero, and LensGuard saves its name and fitted threshold as a gate in \texttt{lensguard-\allowbreak gate.json}. The original result stays unchanged.

\subsubsection{Qualitative analysis}

Images can be inspected during labelling and after the evaluation. The Label screen places each output beside its reference, with the prompt and the acceptance criterion where given, and either image can be enlarged (step~2 of Fig.~\ref{fig:workflow}). In the Report, each count in the verdict comparison opens the images behind it (Fig.~\ref{fig:report}D), so that a researcher can see which outputs an evaluator accepted or rejected against the human verdict. Thresholds are given in each evaluator's own units, and the Provenance panel (Fig.~\ref{fig:report}C) states the sources of the verdicts, the split and the scores, and the LensGuard version.

\subsubsection{Human verdicts}\label{sec:verdicts}

Benchmarks provide human annotations for their own images, tasks and rating rules (Table~\ref{tab:resources}). For other images or decisions, the threshold is best fitted to verdicts on the images under study. In the case studies, the threshold fitted for DINO is 0.67 for image editing and 0.99 for image quality (Table~\ref{tab:results}). Verdicts can be given blind in the Label screen or imported.

\paragraph{Blind labelling}
The reviewer accepts or rejects each output. Verdicts are binary because evaluators are often applied as accept/reject filters (Section~\ref{sec:motivation}), and human reviewers make the same kind of decision on generated images in practice~\cite{ji2026servimage}. Several measures keep the labelling blind. The server never sends a score or the split to the Label screen, images appear in a random order, and file names stay hidden until the verdicts lock. All verdicts lock once the first score is recorded, and the ledger records the source and blindness of each one. Each verdict is saved as it is given, so labelling can stop and resume. The split is frozen before labelling. By default, all outputs that share a reference image become either calibration or held-out images.

\paragraph{Imported verdicts and scores}
Verdicts collected elsewhere can be imported on their own, and LensGuard then draws the split and computes the scores. They can also be imported in one table with existing scores and a split.

\subsection{Sample code snippets analysis}

\subsubsection{Installation}

LensGuard is installed from \href{https://pypi.org/project/lensguard/0.1.1/}{PyPI} and requires Python 3.12 or above. The Studio is built into the package, so Node.js is not needed; the image metrics and figure export are optional extras. The demo runs without a model download, an \href{https://github.com/nazmus-ashrafi/LensGuard/tree/v0.1.1/examples/compressed-photographs}{example project} with 80 image pairs can be run from start to finish, and the \href{https://github.com/nazmus-ashrafi/LensGuard/blob/v0.1.1/README.md\#a-project-step-by-step}{README} gives detailed instructions on how to use the software.

\subsubsection{Usage and customization}

A project prepared in LensGuard needs one \href{https://github.com/nazmus-ashrafi/LensGuard/blob/v0.1.1/README.md\#2-write-the-configuration}{YAML file} and no programming. The YAML file declares all evaluators (Listing~\ref{lst:config}), including LLM judges, each defined by a model, an image order, a question and five described ratings. A judge's rating is rescaled linearly from 1--5 to [0, 1], as in DeepEval~\cite{ip2026deepeval} and Vally~\cite{microsoft2026vally}, which changes neither $J$ nor any decision. The scores of a researcher's own metric are supplied as a CSV file and frozen with the split. A selected gate is applied in a few lines of Python to new scores from the same model and procedure (Listing~\ref{lst:gate}).

\begin{lstlisting}[float=!t, label=lst:config, caption={Evaluators declared in \texttt{lensguard.yaml}, including an LLM judge with the rubric of the image-quality case study.}]
candidates:
  - dino
  - lpips
  - name: ollama:qwen3.5:4b
    images: [reference, output]
    judge_prompt: |
      Compare the output image with the reference image.
      Rate the overall visible degradation of the output relative to the reference.
      Consider all visible differences that impair image quality, including loss of
      detail, noise, changes in colour or contrast, and other visible artifacts.
      Ignore your preference for the subject or the artistic style of the scene.
    ratings:
      1: very annoying degradation
      2: annoying degradation
      3: slightly annoying degradation
      4: perceptible but not annoying degradation
      5: imperceptible degradation
\end{lstlisting}

\begin{lstlisting}[float=!t, label=lst:gate, caption={Applying a gate selected in the Studio to new scores in a pipeline.}]
from lensguard import Gate

gate = Gate.load("lensguard-gate.json")
for image, scores in new_batch:  # scores from the original procedure
    if gate.check(scores) != "passed":
        route_to_human_review(image)
\end{lstlisting}

%% file: sections/03-examples.tex
\section{Illustrative examples\label{sec:examples}}

Section~\ref{sec:testing} reported the results of three case studies (Fig.~\ref{fig:heldout}). This section follows one of these studies, instruction-guided editing. With LensGuard, we examine whether four image metrics can recognize a successful edit.

The images come from ImagenHub~\cite{ku2024imagenhub}, whose authors found that CLIP, DINO and LPIPS correlate only weakly with human ratings on this task. For these three metrics and SigLIP, we use 179 edits, each with its source image and a description of the intended result.

The example has three parts:

\begin{enumerate}
    \item collecting blind human verdicts in the Label screen;
    \item measuring how well each metric agrees with them, as Youden's $J$ with a 95\% interval;
    \item inspecting images on which a metric and the reviewer agree or disagree.
\end{enumerate}

\subsection{Collecting verdicts}

The reviewer opens the Label screen (step~2 of Fig.~\ref{fig:workflow}), which shows the source image, the edit and its description, and accepts or rejects the edit. No evaluator has scored the images at this point, so the scores cannot influence the verdicts. The author judged all 179 edits in this way. Once a project is set up, judging the images is the only manual work.

\subsection{Testing the evaluators}

The project's YAML file declares the metrics, as in Listing~\ref{lst:config}, and the share of calibration images, here 70\%. Before labelling, LensGuard set aside 54 of the 179 edits as the held-out set. It now scores every edit, fits each threshold on the 125 calibration edits and tests it once on the held-out ones. CLIP and, with less certainty, DINO agree with the reviewer beyond chance; the results of LPIPS and SigLIP are inconclusive (Fig.~\ref{fig:heldout}).

\subsection{Inspecting the decisions}

\begin{figure}[!t]
\centering
\includegraphics[width=\linewidth]{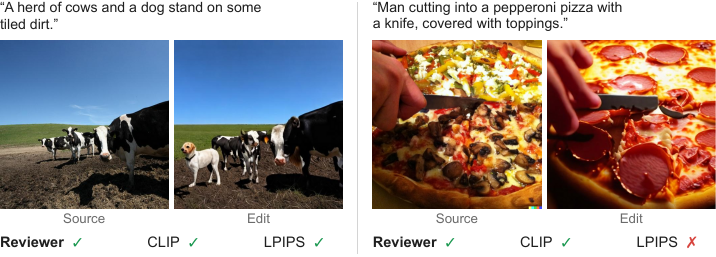}
\caption{Two held-out edits with the decisions of the reviewer, CLIP and LPIPS (tick: accept, cross: reject).}
\label{fig:edits}
\end{figure}

The Report groups the images by the reviewer's verdict and the metric's decision (Fig.~\ref{fig:report}D). In Fig.~\ref{fig:edits}, the reviewer accepted both edits, as the left one adds a dog and the right one changes the pizza as described. CLIP, which compares an edit with its description, passes both. LPIPS, which compares an edit with its source, passes the left edit, which changes less of the image, and blocks the right one, which changes most of it.

A researcher can then save an evaluator whose interval lies above zero as a gate and use it in another pipeline (Listing~\ref{lst:gate}).

This small study illustrates the steps, which are the same for other images and questions. \ref{app:cases} gives the full results and further details of all three studies.

\FloatBarrier

%% file: sections/04-impact.tex
\section{Impact}

LensGuard lets researchers test an automated evaluator against human verdicts on their own images before they rely on it. This is useful in research on image generation, editing and image quality, and in pipelines that filter images automatically. Individual studies have so far set up such tests by hand (Table~\ref{tab:resources}). In LensGuard, a configuration file defines the test, which can then be repeated on other images. Within a project, the software enforces the rules of the test. No score is shown in the Label screen, the verdicts lock once scoring starts, and each threshold is tested once on held-out images.

Such tests matter because unchecked evaluators can mislead a study. Xie et al.~\cite{xie2026guidance} found that raising one setting of an image generator, the guidance scale, improves the scores of most metrics they examined, even when the images become oversaturated. The improvements reported for many guidance methods were therefore exaggerated. In a study of the safety of image generators~\cite{kharlapenko2026rise}, methods that appeared successful under their own judges largely failed under a judge calibrated against human labels.

LensGuard also makes it possible to study whether an evaluator that agrees with human verdicts on one task also does so on another. In our case studies, LPIPS exceeded chance for image quality, but its result for editing was inconclusive (Table~\ref{tab:results}). Repeating the test on further tasks and datasets could show where an evaluator can be relied on. Others can check a shared result, as its frozen file holds the verdicts, scores and split. The thresholds, $J$ and intervals can be recalculated without running a model.

Some limits apply. Each image has one verdict, so agreement between people is not measured. Intervals can be too narrow when images are related. Projects prepared in LensGuard need reference images, whereas scores and verdicts for other tasks can be imported.

%% file: sections/05-conclusions.tex
\section{Conclusions}

LensGuard is an open-source, local-first Python tool that tests whether the accept/reject decisions of automated image evaluators agree with human verdicts. Researchers judge their own images or import existing verdicts, and test image metrics, LLM judges and supplied scores in one project. The rules of such a test are built into the software. In the Label screen, verdicts are given before any score is shown. Each threshold is fitted on calibration images and applied once to held-out images. The result is reported as Youden's $J$ with a 95\% interval, and the images on which an evaluator and the verdicts differ can be inspected in the Studio. The main contribution is a repeatable test that shows which evaluators agree with human verdicts beyond chance on a study's own images. Its result is saved in a frozen file, which can be shared and checked by others.

%% file: sections/06-appendix.tex
\section{Case-study details}\label{app:cases}
\setcounter{table}{0}\renewcommand{\theHtable}{A.\arabic{table}}%

Table~\ref{tab:results} lists the results of the three case studies. The studies are small and differ in images and verdict rule as well as in task. They illustrate the procedure, not the general performance of an evaluator.

\begin{table}[!t]
\centering
\fontsize{9}{11}\selectfont
\caption{Fitted thresholds and held-out results of the three case studies. Sensitivity: accepted outputs that pass; specificity: rejected outputs that are blocked. Intervals as in Fig.~\ref{fig:heldout}.}
\label{tab:results}
\begin{tabularx}{\textwidth}{@{}Xlllll@{}}
\toprule
Evaluator & Passes if score & Sensitivity & Specificity & $J$ & 95\% interval of $J$ \\
\midrule
\multicolumn{6}{@{}l}{\textbf{Personalized generation}: 150 outputs (55 accepts), 106 calibration, 44 held-out} \\
CLIP-I & $\geq 0.857$ & 12 of 16 & 23 of 28 & 0.57 & 0.23 to 0.77 \\
DINO & $\geq 0.604$ & 14 of 16 & 18 of 28 & 0.52 & 0.18 to 0.71 \\
DINOv2 & $\geq 0.698$ & 13 of 16 & 19 of 28 & 0.49 & 0.15 to 0.70 \\
\addlinespace
\multicolumn{6}{@{}l}{\textbf{Instruction-guided editing}: 179 outputs (75 accepts), 125 calibration, 54 held-out} \\
CLIP$^{a}$ & $\geq 0.305$ & 16 of 27 & 20 of 27 & 0.33 & 0.04 to 0.56 \\
DINO$^{a}$ & $\geq 0.670$ & 23 of 27 & 12 of 27 & 0.30 & 0.03 to 0.52 \\
LPIPS & $\leq 0.334$ & 21 of 27 & 11 of 27 & 0.19 & $-0.09$ to 0.43 \\
SigLIP & $\geq 0.108$ & 14 of 27 & 16 of 27 & 0.11 & $-0.17$ to 0.37 \\
\addlinespace
\multicolumn{6}{@{}l}{\textbf{Image quality}: 81 outputs (29 accepts), 57 calibration, 24 held-out} \\
LPIPS & $\leq 0.088$ & 7 of 8 & 15 of 16 & 0.81 & 0.33 to 0.94 \\
DINO & $\geq 0.988$ & 6 of 8 & 14 of 16 & 0.63 & 0.15 to 0.85 \\
Qwen3.5 judge & $\geq 0.875$ & 6 of 8 & 14 of 16 & 0.63 & 0.15 to 0.85 \\
\bottomrule
\end{tabularx}

\footnotesize $^{a}$ Interval above zero only with the current interval method, and for DINO only with all held-out edits.
\end{table}

\subsection{Personalized generation}
DreamBench++~\cite{peng2025dreambench} provides human ratings of how well a generated image preserves a subject or a style. We used one randomly drawn output for each of its 150 concepts and counted one released rating of 3 or 4 (from 0 to 4) as an accept. The scores are the published ones, and the split was stratified by verdict once the ratings were known. The imported split has one reference image on both sides; leaving it out changes no conclusion. This study is the demo packaged with LensGuard.

\subsection{Instruction-guided editing}
An edit was accepted if it matched the description of the intended result. Six descriptions phrased negatively were reworded in positive form before scoring. Some edits of the same photograph have separate source files, which LensGuard treated as different images. As a result, 20 of the 54 held-out edits show a photograph that also occurs among the calibration edits. Naming the photograph in LensGuard's \texttt{split.group\_by} setting would have kept these edits together. Without these 20 held-out edits, $J$ is 0.39 for CLIP (interval 0.02 to 0.66) and 0.33 for DINO ($-0.02$ to 0.57), so only CLIP still exceeds chance. The intervals were recomputed with the method now used by LensGuard~\cite{newcombe1998interval} after the results were known; under the earlier, wider intervals, no evaluator exceeded chance.

The editing images in Figs.~\ref{fig:evaluators} and~\ref{fig:edits} are adapted from photographs by \href{https://www.flickr.com/photos/winchrisabi/309448815/}{winchrisabi}, \href{https://www.flickr.com/photos/entressenkirjasto/5803310289/}{Entressen kirjasto} and \href{https://www.flickr.com/photos/adactio/5915943249/}{Jeremy Keith} (\href{https://creativecommons.org/licenses/by/2.0/}{CC BY 2.0}). The edits are published in \href{https://huggingface.co/datasets/TIGER-Lab/GenAI-Bench}{GenAI-Bench} and the \href{https://huggingface.co/datasets/TIGER-Lab/GenAI-Arena-logs}{GenAI Arena logs} (\href{https://creativecommons.org/licenses/by/4.0/}{CC BY 4.0}).

\subsection{Image quality}
KADID-10k~\cite{lin2019kadid} provides distorted photographs, each with the mean of 30 crowdsourced quality ratings. We used one distorted version of each of its 81 reference images, selected by a rule that used neither ratings nor scores, and counted a mean rating of at least 4 out of 5 as an accept. The intervals are wide because there are only eight held-out accepts. The same photographs, with other distortions, had been used in an earlier evaluation of LPIPS. The LLM judge of Listing~\ref{lst:config} uses the same five-point scale as the human raters, yet its fitted threshold passes only a rating of 5.